\documentclass[11pt]{article}

\usepackage[margin=1in]{geometry}
\usepackage{amsmath,amssymb,amsthm}
\usepackage{graphicx}
\usepackage{float}
\usepackage{booktabs}
\usepackage{natbib}
\usepackage{microtype}
\usepackage{authblk}
\usepackage{etoolbox}
\usepackage{anyfontsize}
\usepackage{xcolor}
\usepackage[
    colorlinks=true,
    linkcolor=cyan,
    citecolor=cyan,
    urlcolor=cyan
]{hyperref}

\newtheorem{theorem}{Theorem}[section]
\newtheorem{lemma}[theorem]{Lemma}
\newtheorem{proposition}[theorem]{Proposition}
\newtheorem{corollary}[theorem]{Corollary}

\theoremstyle{definition}

\theoremstyle{remark}

\newcommand{\PP}{\mathbb P}
\newcommand{\EE}{\mathbb E}

\makeatletter
\patchcmd{\@maketitle}
  {\LARGE \@title}
  {\fontsize{16}{19.2}\selectfont\@title}
  {}{}
\makeatother

\title{\textbf{Heterogeneous Near-Critical Growth and Detection-Time Asymptotics in Cancer Relapse}}
\author[1]{Nicholas Tenkorang}
\author[1]{Foster Nkansah}
\affil[1]{Department of Mathematical Sciences, University of Texas at El Paso}
\date{}

\begin{document}
\maketitle
\noindent\rule{\textwidth}{0.8pt}

\begin{abstract}
Late cancer relapse may arise when residual lesions grow for years before reaching a detectable size. We study a linear birth--death process with heterogeneous net growth rates satisfying $F(r)=cr^\kappa$ near zero. For the defective detection-time tail $A_D(t)=\PP(t<T_D<\infty)$, we establish
\[
A_D(t)\sim \frac{c\kappa}{\beta}
t^{-(\kappa+1)}
\Phi_\kappa\left(\frac{D}{\beta t}\right)
\]
as $D,t\to\infty$, $D/(\beta t)\to\infty$, and $\log[D/(\beta t)]=o(t)$. The leading law extends to distributions regularly varying at zero with index $\kappa$, yielding $A_D(bt)/A_D(t)\to b^{-(\kappa+1)}$ for fixed $b>1$. Polynomial threshold growth produces a logarithmic correction, while at a fixed threshold the tail is bounded by a decaying exponential. Poisson seeding extends the result to patient relapse with a no-recurrence plateau.
Numerical calculations show where the approximation is accurate and where finite-size effects dominate. Simulations show that near-critical growth and dormancy models can fit early recurrence similarly yet predict substantially different risks between years 15 and 30. Discrimination depends on model flexibility, growth rate heterogeneity, and cohort size. For the power-law growth family, a total variation bound quantifies the limited information about seeding intensity and growth rate scale in late recurrence data. Within the intermediate scaling regime, the model predicts declining relapse rates, contrasting with the approximately steady distant recurrence rates reported for oestrogen-receptor-positive breast cancer. These results characterize prolonged relapse under heterogeneous growth and its implications for statistical inference.
\end{abstract}


\medskip
\noindent\rule{\textwidth}{0.3pt}

\section{Introduction}

Cancer can recur many years after treatment. In a breast cancer cohort of 20{,}315 women who remained free of recurrence for ten years, 2{,}595 experienced recurrence during subsequent follow-up extending to 32 years after diagnosis \cite{LateRecurrence}. One explanation is that residual metastatic lesions grow stochastically until they reach a detectable size. Branching processes provide a natural framework for modelling this behaviour \cite{AthreyaNey}. Avanzini and Antal \cite{AvanziniAntal2019} developed a branching process model of cancer recurrence, while Avanzini \cite{AvanziniThesis} derived exact and asymptotic results for detection times under fixed growth rates.

Heterogeneity in tumour growth offers another explanation for prolonged recurrence. Gasparini and Humphreys \cite{GasparaniHumphreys2022} modelled tumour growth with gamma-distributed inverse growth rates together with distant metastatic spread, and Levy \cite{Levy2026} modelled variation in the sizes and numbers of metastatic lesions under a common growth rate. Ernst et al.\ \cite{Ernst2018} showed that random division rates can generate heavy tails in tumour size distributions. Related branching process results include the near-critical population maxima studied by Pakes \cite{Pakes1998} and the escape times under random mutational fitness examined by Foo et al.\ \cite{FooLederZhu2014}. Alternative explanations involve stochastic dormancy and reactivation. Sfakianakis et al.\ \cite{Sfakianakis2026} investigated the role of cell death and heavy-tailed dormancy periods, while Caldwell and Lander \cite{CaldwellLander2025} examined stochastic recurrence following the loss of proliferative control.

To our knowledge, the detection time distribution of a mixture of near-critical lineages, in a joint limit of threshold and time, has not been characterised. We consider a linear birth--death process in which each metastatic lineage has a random net growth rate with $F(r)=cr^\kappa$ near zero. We establish an explicit scaling law for the defective detection-time tail as the detection threshold and observation time increase jointly. The result extends to growth-rate distributions regularly varying at zero and yields a limiting ratio for successive follow-up times. We also give an exponential upper bound at fixed thresholds and extend the scaling law to patient relapse through Poisson seeding.

We assess the theory using exact numerical calculations and analytical bounds, and explore numerically the transition beyond the intermediate scaling regime. Simulations compare near-critical growth, stochastic dormancy, and lognormal growth. Allowing greater flexibility in the dormancy model substantially reduces likelihood separation, while models fitting the first decade closely can produce markedly different predictions for recurrence between years 15 and 30. We further establish a total variation bound that quantifies limited identification of seeding intensity and growth rate scale from late recurrence data, and examine inference for $\kappa$ through profile likelihood and coverage simulations.

These results provide a mathematical account of prolonged recurrence under heterogeneous growth and clarify its implications for statistical inference. They also yield a testable prediction for the decline of relapse rates within the intermediate scaling regime. The main contribution is the joint detection-time asymptotic law, its extension to regularly varying growth distributions, and its consequences for recurrence prediction and parameter identification. 

The remainder of the paper is organized as follows. Section~\ref{sec:model} introduces the model, Sections~\ref{sec:theory}--\ref{sec:patient} develop the theory and patient relapse extension, and Section~\ref{sec:num} presents numerical results. Section~\ref{sec:mech} examines recurrence mechanisms and identifiability, Section~\ref{sec:clin} discusses clinical implications, and Section~\ref{sec:discussion} concludes.

\section{Model}\label{sec:model}

Consider a linear birth--death process starting from one cell at time $0$. Each cell divides at rate $\beta+r$ and dies at rate $\beta$, where $\beta>0$ and $r>0$ is the net growth rate. Each lineage independently draws its growth rate from a distribution $F$ satisfying
\begin{equation}\label{eq:F}
F(r)=cr^\kappa,\qquad 0\le r\le r_0,
\qquad \kappa>0,\quad c>0.
\end{equation}

Let $N_t$ denote the population at time $t$, and define the detection time for an integer threshold $D\ge2$ as
\[
T_D=\inf\{t\ge0:N_t\ge D\},
\]
with $T_D=\infty$ if the lineage becomes extinct before reaching $D$. A lineage may reach $D$ and subsequently become extinct without changing its detection time. Writing $\rho=\beta/(\beta+r)$, the probability of eventual detection is
\[
p_D(r)=\PP_r(T_D<\infty)
=\frac{1-\rho}{1-\rho^D}.
\]
We study the defective detection-time tail
\[
G(t\mid r)=\PP_r(t<T_D<\infty),
\qquad
A_D(t)=\int G(t\mid r)\,dF(r).
\]
In particular, $A_D(t)\to0$ as $t\to\infty$, while
$A_D(0)=\int p_D(r)\,dF(r)<1$.
The conditional tail is $A_D(t)/A_D(0)$.

For the asymptotic analysis, define
\[
L=\frac{D}{\beta t},\qquad
\Phi_\kappa(L)=
\int_0^\infty x^\kappa
\left[1-\exp(-Lxe^{-x})\right]dx,
\]
and, for $L>e$, let $a=a(L)$ denote the larger solution of $ae^{-a}=1/L$.

\paragraph{Exact population distribution.}
For $x=rt$, define
\[
s_t=\frac{r}{\beta+r-\beta e^{-x}},
\qquad
q_t=\frac{re^{-x}}{\beta+r-\beta e^{-x}}.
\]
The population size follows a geometric distribution conditional on survival, giving
\begin{equation}\label{eq:geom}
\PP_r(N_t\ge m)=s_t(1-q_t)^{m-1},
\qquad m\ge1.
\end{equation}
To obtain this result, the probability generating function $f_t(z)=\EE_r[z^{N_t}]$ satisfies
\[
\frac{\partial f_t}{\partial t}
=(\beta+r)f_t^2-(2\beta+r)f_t+\beta,
\qquad f_0(z)=z,
\]
with solution
\[
f_t(z)=1-s_t+\frac{s_tq_tz}{1-(1-q_t)z}.
\]
This expression gives probability $1-s_t$ at zero and a geometric distribution with parameter $q_t$ on the positive integers.

\section{Intermediate-Time Scaling Theory}\label{sec:theory}

\begin{theorem}\label{thm:main}
Suppose \eqref{eq:F} holds. As $t,D\to\infty$, with
$L=D/(\beta t)\to\infty$ and $\log L=o(t)$,
\[
A_D(t)=\frac{c\kappa}{\beta}\,
t^{-(\kappa+1)}\Phi_\kappa(L)(1+o(1)),
\qquad
\Phi_\kappa(L)=\frac{a^{\kappa+1}}{\kappa+1}
\left(1+O(a^{-1})\right),
\]
where $a=\log L+\log\log L+o(1)$. Consequently,
\[
A_D(t)\sim
\frac{c\kappa}{\beta(\kappa+1)}
\left(\frac at\right)^{\kappa+1}.
\]
\end{theorem}

The result describes joint scaling rather than a fixed power of $t$. Its effective exponent depends on the growth of $D$. For example, if $D(t)\sim\beta t e^{\sqrt t}$, then $a\sim\sqrt t$ and
$A_D(t)\asymp t^{-(\kappa+1)/2}$.

\begin{corollary}\label{cor:poly}
If $D(t)\sim t^p$ for $p>1$, then
\[
A_D(t)\sim
C\,t^{-(\kappa+1)}(\log t)^{\kappa+1},
\qquad
C=\frac{c\kappa(p-1)^{\kappa+1}}
{\beta(\kappa+1)}.
\]
Thus $A_D(t)$ is regularly varying with index
$-(\kappa+1)$.
\end{corollary}

\subsection{Proof of Theorem~\ref{thm:main}}

\paragraph{Step 1: Bounds for the detection probability.}
For $0<\varepsilon<1$, let
\[
\eta=\frac{2\beta+r}{r\varepsilon^2D}<1.
\]
Then
\[
\PP_r(N_t\ge D)
\le \PP_r(T_D\le t)
\le
\frac{\PP_r(N_t\ge(1-\varepsilon)D)}
{1-\eta}.
\]
The first inequality follows from the definition of $T_D$. For the second, $M_s=N_se^{-rs}$ is a martingale. Starting from $D$ cells,
\[
\operatorname{Var}(M_s)
=D\frac{2\beta+r}{r}(1-e^{-rs})
\le D\frac{2\beta+r}{r}.
\]
Chebyshev's inequality therefore gives
\[
\PP_r\bigl(N_s<(1-\varepsilon)D
\mid N_0=D\bigr)\le\eta.
\]
Applying the strong Markov property at $T_D$ establishes the upper bound.

\paragraph{Step 2: Bound for eventual detection.}
Set $h=\log(1+r/\beta)$. Since
\[
p_D(r)=\frac{1-e^{-h}}{1-e^{-Dh}}
=(1-e^{-h})
+\frac{1-e^{-h}}{e^{Dh}-1},
\]
and the two terms are bounded by $r/\beta$ and $1/D$, respectively,
\[
p_D(r)\le\frac r\beta+\frac1D.
\]

\paragraph{Step 3: Uniform approximation in the main region.}
Let $x_0=\sqrt a$, $z(x)=Lxe^{-x}$, and
$\varepsilon=L^{-1/4}$.

\begin{lemma}\label{lem:bulk}
Uniformly for $x=rt\in[x_0,2a]$,
\[
\left|
\frac{G(t\mid r)}{p_D(r)}
-\bigl(1-e^{-z(x)}\bigr)
\right|
\le C\left[
\frac{a}{\beta t}+e^{-x_0}
+\varepsilon+\frac1{\varepsilon^2Lx_0}
+e^{-c_0Lx_0}
\right]\longrightarrow0,
\]
where $C,c_0>0$ are constants.
\end{lemma}

\emph{Proof.}
Write $v=r/\beta=x/(\beta t)$,
$u=e^{-x}$, and $\rho=(1+v)^{-1}$. Then
\[
s_t=\frac{v}{1+v-u},
\qquad
q_t=\frac{vu}{1+v-u},
\qquad
p_D(r)=\frac{v}{(1+v)(1-\rho^D)}.
\]
Consequently,
\[
\frac{s_t}{p_D(r)}
=\frac{1-\rho^D}{1-\rho u},
\qquad
Dq_t=\frac{z(x)}{1+v-u}.
\]
Throughout the stated interval,
$v\le2a/(\beta t)=o(1)$ and
$u\le e^{-x_0}$. Hence
\[
\left|\frac{s_t}{p_D(r)}-1\right|
\le C(e^{-x_0}+\rho^D),
\qquad
\left|\frac{Dq_t}{z(x)}-1\right|
\le C\left(\frac{a}{\beta t}+e^{-x_0}\right).
\]
Moreover,
\[
\rho^D
\le\exp\left(-\frac{Dv}{1+v}\right)
\le e^{-Lx_0/2}.
\]

Using $-\log(1-q_t)=q_t\{1+O(q_t)\}$ and
\[
\sup_{z\ge0}
|e^{-(1+b)z}-e^{-z}|\le C|b|,
\]
we obtain, uniformly,
\[
(1-q_t)^{D-1}
=e^{-z(x)}
+O\left(\frac{a}{\beta t}+e^{-x_0}\right).
\]

Let $m=\lceil(1-\varepsilon)D\rceil$. The bounds from Step 1 and \eqref{eq:geom} give
\[
1-\frac{s_t}{p_D(r)}
\frac{(1-q_t)^{m-1}}{1-\eta}
\le\frac{G(t\mid r)}{p_D(r)}
\le
1-\frac{s_t}{p_D(r)}(1-q_t)^{D-1}.
\]
Since $m/D=1-\varepsilon+O(D^{-1})$, replacing $D$ by $m$ changes the exponential approximation by at most
$\varepsilon/e+O(D^{-1})$. Also,
\[
\eta=\frac{2+v}{\varepsilon^2Lx}
\le\frac3{\varepsilon^2Lx_0}.
\]
Combining these estimates proves the lemma. With $\varepsilon=L^{-1/4}$, every error term vanishes.
$\square$

\paragraph{Step 4: Contributions outside the main region.}
We bound the contributions from rates above and below the interval of Lemma~\ref{lem:bulk}.

For $x\ge2a$, a lineage detected after time $t$ must satisfy $1\le N_t<D$. Thus
\[
\begin{aligned}
G(t\mid r)
&\le\PP_r(1\le N_t<D)\\
&=s_t\{1-(1-q_t)^{D-1}\}\\
&\le(D-1)s_tq_t
\le C\frac r\beta Lxe^{-x}.
\end{aligned}
\]
Integrating over $2a/t\le r\le r_0$ gives
\[
\frac{Cc\kappa}{\beta}t^{-(\kappa+1)}
L\,\Gamma(\kappa+2,2a).
\]
Since
\[
L\,\Gamma(\kappa+2,2a)
\le C'L(2a)^{\kappa+1}e^{-2a}
=O(a^\kappa e^{-a}),
\]
this contribution is negligible relative to the leading term.

For $r>r_0$, the bound
$G(t\mid r)\le De^{-rt}$ gives a contribution at most $De^{-r_0t}$, which is negligible because $\log D=o(t)$.

Finally, for $x\le x_0$, Step 2 yields
\[
\int_0^{x_0/t}G(t\mid r)\,dF(r)
\le
\frac{c\kappa}{\beta(\kappa+1)}
\left(\frac{x_0}{t}\right)^{\kappa+1}
+\frac cD\left(\frac{x_0}{t}\right)^\kappa
=o\left(t^{-(\kappa+1)}a^{\kappa+1}\right).
\]

\paragraph{Step 5: Assembly.}
On the main region,
$p_D(r)\sim r/\beta$ uniformly. Combining this with Lemma~\ref{lem:bulk} and the negligible contributions above gives
\[
\begin{aligned}
A_D(t)
&=\frac{c\kappa}{\beta}
\int_0^\infty r^\kappa
\left(1-e^{-Lrt e^{-rt}}\right)dr\,
(1+o(1))\\
&=\frac{c\kappa}{\beta}
t^{-(\kappa+1)}\Phi_\kappa(L)(1+o(1)).
\end{aligned}
\]
The integrand defining $\Phi_\kappa$ has its principal transition near $x=a$, where $Lxe^{-x}=1$. This transition has width $O(1)$, giving
\[
\Phi_\kappa(L)
=\frac{a^{\kappa+1}}{\kappa+1}+O(a^\kappa).
\]
The theorem follows. $\square$

\subsection{Second-Order Correction}

\begin{proposition}\label{prop:gamma}
As $L\to\infty$,
\[
\Phi_\kappa(L)
=\frac{a^{\kappa+1}}{\kappa+1}
+\gamma_Ea^\kappa+o(a^\kappa),
\]
where $\gamma_E$ is Euler's constant.
\end{proposition}

\emph{Proof.}
Set $x=a+v$. Since $Lae^{-a}=1$,
\[
Lxe^{-x}=(1+v/a)e^{-v}.
\]
The transition profile converges to
$1-\exp(-e^{-v})$, the survival function of the standard Gumbel distribution. Thus
\[
\begin{aligned}
\Phi_\kappa(L)
-\frac{a^{\kappa+1}}{\kappa+1}
=a^\kappa\int_{-a}^\infty
(1+v/a)^\kappa
\left[
1-e^{-(1+v/a)e^{-v}}
-\mathbf1\{v<0\}
\right]dv.
\end{aligned}
\]
The limiting integral equals the mean of the standard Gumbel distribution:
\[
\int_{-\infty}^{\infty}
\left[1-e^{-e^{-v}}-\mathbf1\{v<0\}\right]dv
=\gamma_E.
\]

To justify convergence, consider $v>0$. For sufficiently large $a$,
\[
0\le1-e^{-(1+v/a)e^{-v}}
\le e^{-v(1-1/a)},
\qquad
(1+v/a)^\kappa\le e^{\kappa v/a},
\]
giving an integrable bound when $a\ge2\kappa+2$.

For $-a/2\le v<0$, the absolute value of the bracket is bounded by
$\exp(-e^{|v|}/2)$. For $1\le x\le a/2$,
\[
Lxe^{-x}\ge\frac12e^{a/2},
\]
so the contribution is
$O(a^{\kappa+1}e^{-e^{a/2}/2})$.
The remaining interval $0<x<1$ contributes $O(1)=o(a^\kappa)$.

Dominated convergence now gives the stated expansion.
$\square$

The correction describes the scaling function $\Phi_\kappa$.

\subsection{Regular Variation in Growth Rates}

The leading asymptotic law extends beyond the exact power law in \eqref{eq:F}.

\begin{theorem}\label{thm:rv}
Suppose $F$ is a distribution function on $[0,\infty)$ satisfying
\[
F(r)=r^\kappa\ell(1/r)
\]
near zero, where $\kappa>0$ and $\ell$ is slowly varying at infinity. Under the conditions of Theorem~\ref{thm:main},
\[
A_D(t)\sim
\frac{\kappa}{\beta(\kappa+1)}
\frac at F\left(\frac at\right).
\]
Equivalently,
\[
A_D(t)\sim
\frac{\kappa}{\beta(\kappa+1)}
\left(\frac at\right)^{\kappa+1}
\ell(t/a).
\]
\end{theorem}

\emph{Proof.}
Let $h=a/t$. By Lemma~\ref{lem:bulk},
\[
G(t\mid r)
=p_D(r)\{1-e^{-z(rt)}+o(1)\}
\]
uniformly for $rt\in[x_0,2a]$, where
$p_D(r)=(r/\beta)(1+o(1))$.

Karamata's theorem gives
\[
\int_0^h r\,dF(r)
=hF(h)-\int_0^hF(r)\,dr
\sim\frac{\kappa}{\kappa+1}hF(h).
\]
The uniform approximation error contributes
$o(hF(h))$, since
\[
\int_0^{2h}r\,dF(r)
\sim\frac{\kappa}{\kappa+1}
2^{\kappa+1}hF(h).
\]

On the main interval, write
\[
1-e^{-z(x)}=\mathbf1\{x<a\}+\psi(x).
\]
The leading contribution is
\[
\int_{x_0/t}^{h}r\,dF(r)
\sim\frac{\kappa}{\kappa+1}hF(h).
\]
Indeed, Potter's bounds imply, for
$\delta'\in(0,\kappa)$,
\[
F(\epsilon h)\le
C\epsilon^{\kappa-\delta'}F(h),
\qquad
\epsilon=\frac{x_0}{a}=a^{-1/2},
\]
so
\[
\int_0^{x_0/t}r\,dF(r)
\le\epsilon hF(\epsilon h)
=o(hF(h)).
\]

To control $\psi$, fix $\delta\in(0,1)$.
Outside $[(1-\delta)a,(1+\delta)a]$, the exponential transition error vanishes uniformly. Within this interval, the uniform convergence theorem for regular variation gives
\[
\begin{aligned}
F((1+\delta)h)-F((1-\delta)h)
=F(h)\bigl[
(1+\delta)^\kappa-(1-\delta)^\kappa+o(1)
\bigr].
\end{aligned}
\]
Its weighted contribution is bounded by
$hF(h)\{C\delta+o(1)\}$.
Taking $t\to\infty$ and then $\delta\downarrow0$ shows that the correction is $o(hF(h))$.

It remains to bound the tails. For $r\ge2h$ and $r\le r_0$, Step 4 of Theorem~\ref{thm:main} gives
\[
G(t\mid r)\le
C\frac r\beta Lrt e^{-rt}
=:\varphi(r).
\]
This function decreases for $rt\ge2a$. Integration by parts yields
\[
\int_{2h}^{r_0}\varphi\,dF
\le\varphi(r_0)F(r_0)
+\int_{2h}^{r_0}F(r)|\varphi'(r)|\,dr.
\]
The first term is exponentially small. Using Potter's bounds,
\[
F(r)\le CF(h)(r/h)^{\kappa+\delta'}
\]
for $r\ge h$, the second term is bounded by
\[
\begin{aligned}
CF(h)\frac{L}{\beta t}
\int_{2a}^{\infty}
\left(\frac xa\right)^{\kappa+\delta'}
\left|
\frac{d}{dx}(x^2e^{-x})
\right|dx
=O(hF(h)e^{-a})
=o(hF(h)).
\end{aligned}
\]
For $r>r_0$, the contribution is at most
$De^{-r_0t}=o(hF(h))$.

Finally, for $r<x_0/t$,
\[
\int_0^{x_0/t}G\,dF
\le
C\frac{x_0}{t}F(x_0/t)
+\frac{F(x_0/t)}D
=o(hF(h)),
\]
using $D/t=\beta L\gg a$.

Therefore,
\[
A_D(t)\sim
\frac1\beta\int_0^h r\,dF(r)
\sim\frac{\kappa}{\beta(\kappa+1)}hF(h),
\]
which proves the theorem. $\square$

\begin{corollary}[Time Ratios]\label{cor:ratio}
Under the conditions of Theorem~\ref{thm:rv}, for fixed $b>1$,
\[
\frac{A_D(bt)}{A_D(t)}
\longrightarrow b^{-(\kappa+1)}.
\]
The same limit holds for the patient relapse excess
$\PP(\tau_D>t)-q_D$ under the Poisson seeding model of Corollary~\ref{cor:pois}.
\end{corollary}

\emph{Proof.}
Since
$a(L/b)/a(L)\to1$,
\[
\frac{a(L/b)/(bt)}{a(L)/t}
\longrightarrow b^{-1}.
\]
The uniform convergence theorem for regularly varying functions gives
\[
\frac{F(a(L/b)/(bt))}
{F(a(L)/t)}
\longrightarrow b^{-\kappa}.
\]
Combining these limits with Theorem~\ref{thm:rv} proves the first assertion.

For Poisson seeding over a fixed interval, the same regular variation argument gives
$A_D(t-s)/A_D(t)\to1$ uniformly for bounded $s$. Hence
\[
\PP(\tau_D>t)-q_D\sim q_DUA_D(t),
\]
and the patient relapse ratio has the same limit.
$\square$

For the exact power law, Theorem~\ref{thm:main} provides the finite $L$ approximation
\[
\frac{A_D(bt)}{A_D(t)}
\approx b^{-(\kappa+1)}
\frac{\Phi_\kappa(L/b)}{\Phi_\kappa(L)}.
\]
Its leading correction is
$(1-\log b/a)^{\kappa+1}$.
Table~\ref{tab:ratio} reports the corresponding values for the clinical scenarios.

\paragraph{Numerical verification.}
We examine the joint regime $D=t^2$, with
$\kappa=\beta=1$ and
\[
F(r)=\frac{r}{1+\log(1/r)},
\qquad 0<r\le1.
\]
The ratios of the integrated bounds in Section~\ref{sec:num} to the approximation of Theorem~\ref{thm:rv} are
\[
\begin{gathered}
\relax [1.205,1.336],\quad
[1.218,1.269],\quad
[1.195,1.217],\\
[1.184,1.199],\quad
[1.160,1.167]
\end{gathered}
\]
at $t=200,10^3,5\times10^3,10^4,5\times10^4$, respectively. The bounds approach one slowly, consistent with the corrections of order $a^{-1}$.

\subsection{Exponential Decay at Fixed Thresholds}

\begin{proposition}\label{prop:cutoff}
For fixed $D\ge2$ and $\beta>0$, under \eqref{eq:F}, there exist constants $C_D,c_D>0$ such that
\[
A_D(t)\le C_De^{-c_Dt},
\qquad t\ge0.
\]
\end{proposition}

\emph{Proof.}
Let $Q_r$ denote the generator on
$\{1,\ldots,D-1\}$, with absorption at $0$ and $D$, and let $h_r$ be the vector of eventual detection probabilities from these states. Then
\[
G(t\mid r)=e_1^\top e^{tQ_r}h_r,
\qquad 0\le h_r\le1.
\]

For $r\in[0,r_0]$, the matrix $Q_r$ has a strictly negative spectral bound $-\lambda(r)$. Its entries depend continuously on $r$, and it is similar to a symmetric matrix through transformations bounded uniformly on this compact interval. Thus
\[
\lambda_0=\min_{r\in[0,r_0]}\lambda(r)>0,
\qquad
\|e^{tQ_r}\|\le C_De^{-\lambda_0t}.
\]
For $r>r_0$, Step 4 of Theorem~\ref{thm:main} gives
\[
G(t\mid r)\le De^{-rt}
\le De^{-r_0t}.
\]
Integrating over $F$ establishes the result.
$\square$

Thus, for every fixed detection threshold, the tail satisfies an exponential bound. The intermediate scaling of Theorem~\ref{thm:main} arises in the joint regime $t\ll D/\beta$.

\section{From Individual Metastases to Patient Relapse}\label{sec:patient}

Suppose metastatic seeds arrive according to a Poisson process with intensity $u(s)$ on $[0,T_0]$, where $U=\int_0^{T_0}u(s)\,ds$. Each seed independently draws a growth rate from $F$. Let $\tau_D$ denote the first detection time among all seeds, and define the expected number detected by time $t$ as
\[
\Lambda_D(t)=\int_0^{\min(t,T_0)}
u(s)\PP(T_D\le t-s)\,ds.
\]
By Poisson thinning,
\begin{equation}\label{eq:pois}
\PP(\tau_D>t)=e^{-\Lambda_D(t)},
\qquad
\Lambda_D(\infty)-\Lambda_D(t)
=\int_0^{T_0}u(s)A_D(t-s)\,ds,
\quad t\ge T_0.
\end{equation}

\begin{corollary}\label{cor:pois}
Suppose $T_0<\infty$, $0<U<\infty$, and the growth rates are independent. Let
$q_D=e^{-\Lambda_D(\infty)}$ denote the probability of no detected relapse. Under the conditions of Theorem~\ref{thm:main},
\[
\Lambda_D(\infty)-\Lambda_D(t)\sim UA_D(t),
\qquad
\PP(\tau_D>t)-q_D\sim q_DUA_D(t).
\]
Consequently,
\[
\PP(\tau_D>t\mid\tau_D<\infty)
\sim
\frac{q_DU}{1-q_D}
\frac{c\kappa}{\beta}
t^{-(\kappa+1)}
\Phi_\kappa\left(\frac{D}{\beta t}\right).
\]
\end{corollary}

\emph{Proof.}
For $s\in[0,T_0]$, both $(t-s)/t$ and
$L(t-s)/L(t)$ converge uniformly to one. Since $a(L)\sim\log L$, also $\Phi_\kappa(L(t-s))/\Phi_\kappa(L(t))\to1$ uniformly, and Theorem~\ref{thm:main}, applied along any sequence $t-s_t$, therefore gives
\[
A_D(t-s)=A_D(t)(1+o(1))
\]
uniformly over the seeding interval. Integrating in \eqref{eq:pois} yields
\[
\Lambda_D(\infty)-\Lambda_D(t)\sim UA_D(t).
\]
Writing $\Delta_D(t)=\Lambda_D(\infty)-\Lambda_D(t)$,
\[
\PP(\tau_D>t)-q_D
=q_D\left(e^{\Delta_D(t)}-1\right)
\sim q_DUA_D(t),
\]
since $\Delta_D(t)\to0$. Dividing by $1-q_D$ and applying Theorem~\ref{thm:main} completes the proof. $\square$

Thus, patient relapse inherits the intermediate scaling law, with $q_D$ representing the probability of no detected recurrence.

\section{Numerical Investigations}\label{sec:num}

We assess the approximations in Theorem~\ref{thm:main} and Proposition~\ref{prop:gamma} through numerical calculations. We set $\beta=1$ and $F(r)=r^\kappa$ on $[0,1]$. The scaling approximation is $\kappa t^{-(\kappa+1)}\Phi_\kappa(L)$, while the leading approximation is $\frac{\kappa}{\kappa+1}(a/t)^{\kappa+1}$. The correction involving Euler's constant replaces $\Phi_\kappa(L)$ with $a^{\kappa+1}/(\kappa+1)+\gamma_Ea^\kappa$.

\paragraph{Exact computation.}
Let $Q_r$ be the generator restricted to states $1,\ldots,D-1$, with absorption at $0$ and $D$. Define
\[
h_r(j)=\frac{1-\rho^j}{1-\rho^D},
\]
the probability of eventual detection from state $j$. Then
\begin{equation}\label{eq:exactG}
G(t\mid r)=e_1^\top e^{tQ_r}h_r.
\end{equation}
This expression evaluates the defective tail directly. We solve the backward equation $u'=Q_ru$, $u(0)=h_r$, using an implicit Radau solver with relative tolerance $10^{-10}$ for $D\in\{300,500\}$. Integration over $r$ uses a logarithmic grid of $90$ points on $[10^{-4},1]$.

The omitted contribution below $h=10^{-4}$ satisfies
\[
\int_0^h G(t\mid r)\,dF(r)
\le
\frac{\kappa h^{\kappa+1}}{\beta(\kappa+1)}
+\frac{h^\kappa}{D}.
\]
For $\kappa=1$, this bound is $3.4\times10^{-7}$ at $D=300$ and $2.1\times10^{-7}$ at $D=500$, representing less than $0.09\%$ and $0.04\%$, respectively, of the smallest exact values in Table~\ref{tab:exact}. The calculations agree with independent sparse matrix exponential evaluations. Doubling the integration grid changes the results for $D=300$ by less than $10^{-5}$ in relative terms.

\begin{table}[ht]
\centering\small
\caption{Approximation divided by the exact value from \eqref{eq:exactG}, with $\beta=1$ and $F(r)=r^\kappa$ on $[0,1]$. The final column gives the population-size proxy relative to the exact value.}
\label{tab:exact}
\begin{tabular}{rrrrrrrrrr}
\toprule
$\kappa$&$D$&$t$&$L$&$a$&exact&scaling&sharp&$\gamma$ corr.&proxy\\
\midrule
1&300&15&20.0&4.50&$4.53\!\times\!10^{-2}$&1.432&0.992&1.247&1.005\\
1&300&30&10.0&3.58&$9.50\!\times\!10^{-3}$&1.216&0.748&0.990&1.014\\
1&300&60&5.0&2.54&$1.66\!\times\!10^{-3}$&1.137&0.541&0.786&1.050\\
1&300&100&3.0&1.51&$3.93\!\times\!10^{-4}$&1.190&0.291&0.513&1.144\\
1&500&15&33.3&5.14&$5.55\!\times\!10^{-2}$&1.446&1.059&1.297&1.002\\
1&500&30&16.7&4.26&$1.23\!\times\!10^{-2}$&1.218&0.823&1.046&1.006\\
1&500&60&8.3&3.32&$2.34\!\times\!10^{-3}$&1.114&0.655&0.882&1.019\\
1&500&100&5.0&2.54&$6.21\!\times\!10^{-4}$&1.095&0.521&0.757&1.049\\
2&300&15&20.0&4.50&$2.22\!\times\!10^{-2}$&1.601&0.809&1.120&1.006\\
2&300&30&10.0&3.58&$2.19\!\times\!10^{-3}$&1.308&0.517&0.767&1.016\\
2&300&60&5.0&2.54&$1.78\!\times\!10^{-4}$&1.209&0.286&0.480&1.047\\
2&300&100&3.0&1.51&$2.43\!\times\!10^{-5}$&1.254&0.095&0.204&1.117\\
2&500&15&33.3&5.14&$2.95\!\times\!10^{-2}$&1.610&0.911&1.218&1.003\\
2&500&30&16.7&4.26&$3.07\!\times\!10^{-3}$&1.300&0.624&0.877&1.007\\
2&500&60&8.3&3.32&$2.69\!\times\!10^{-4}$&1.168&0.419&0.638&1.021\\
2&500&100&5.0&2.54&$4.04\!\times\!10^{-5}$&1.148&0.272&0.456&1.047\\
\bottomrule
\end{tabular}
\end{table}

Table~\ref{tab:exact} shows that the scaling approximation exceeds the exact values by $9$--$31\%$ for $t\ge30$ and by $43$--$61\%$ at $t=15$. The leading approximation in $a$ can differ by factors of $2$--$10$ at longer times, reflecting the finite values $a\le5.1$. These thresholds are smaller than those considered in the clinical scenarios and illustrate the effect of finite population size.

\paragraph{Bounds for large detection thresholds.}
For larger $D$, we use the analytical bounds of Step~1 in the proof of Theorem~\ref{thm:main}. Since $\{N_t\ge D\}\subseteq\{T_D\le t\}$,
\[
G(t\mid r)\le
p_D(r)-\PP_r(N_t\ge D),
\]
which defines the population-size proxy. The martingale bound also gives
\[
G(t\mid r)\ge
p_D(r)-
\frac{\PP_r(N_t\ge(1-\varepsilon)D)}
{1-\eta},
\qquad \eta<1.
\]

We integrate these bounds over $F$ using $6000$ logarithmically spaced points and optimize the lower bound over $60$ admissible values of $\varepsilon$. Refining to $24000$ points and $240$ values changes the upper bound by less than $10^{-10}$ in relative terms and the lower bound by less than $10^{-4}$ for $D\ge10^6$, with a maximum change of $6\times10^{-3}$ for $D=10^4$. At $D=300,500$, the proxy differs from the exact value by at most $1.6\%$ for $t\le30$, $5\%$ at $t=60$, and $14\%$ at $t=100$. Table~\ref{tab:largeD} compares the scaling approximation with both numerically evaluated bounds.

\begin{table}[ht]
\centering\small
\caption{Scaling approximation relative to the numerically evaluated bounds for $A_D(t)$, with $\beta=1$. The ratio of the lower to upper bound is at least $0.94$ for $D\ge10^6$.}
\label{tab:largeD}
\begin{tabular}{rrrrrrr}
\toprule
$\kappa$&$D$&$t$&$a/t$&lower/upper&$\Phi$/lower&$\Phi$/upper\\
\midrule
1&$10^{4}$&50&0.1457&0.915&1.264&1.156\\
1&$10^{4}$&200&0.0282&0.803&1.290&1.035\\
1&$10^{4}$&1000&0.0036&0.324&3.086&1.001\\
1&$10^{6}$&50&0.2485&0.992&1.227&1.216\\
1&$10^{6}$&200&0.0545&0.984&1.068&1.050\\
1&$10^{6}$&1000&0.0091&0.964&1.047&1.009\\
1&$10^{8}$&50&0.3473&0.999&1.278&1.277\\
1&$10^{8}$&200&0.0794&0.998&1.068&1.066\\
1&$10^{8}$&1000&0.0142&0.996&1.016&1.012\\
1&$10^{10}$&50&0.4443&1.000&1.337&1.337\\
1&$10^{10}$&200&0.1038&1.000&1.082&1.082\\
1&$10^{10}$&1000&0.0191&0.999&1.016&1.015\\
2&$10^{4}$&50&0.1457&0.867&1.385&1.201\\
2&$10^{4}$&200&0.0282&0.706&1.481&1.046\\
2&$10^{4}$&1000&0.0036&0.220&4.597&1.011\\
2&$10^{6}$&50&0.2485&0.987&1.284&1.267\\
2&$10^{6}$&200&0.0545&0.974&1.090&1.062\\
2&$10^{6}$&1000&0.0091&0.943&1.073&1.011\\
2&$10^{8}$&50&0.3473&0.998&1.338&1.335\\
2&$10^{8}$&200&0.0794&0.997&1.083&1.079\\
2&$10^{8}$&1000&0.0142&0.993&1.021&1.015\\
2&$10^{10}$&50&0.4443&1.000&1.404&1.404\\
2&$10^{10}$&200&0.1038&1.000&1.097&1.097\\
2&$10^{10}$&1000&0.0191&0.999&1.019&1.018\\
\bottomrule
\end{tabular}
\end{table}

\begin{figure}[ht]
\centering
\includegraphics[width=\textwidth]{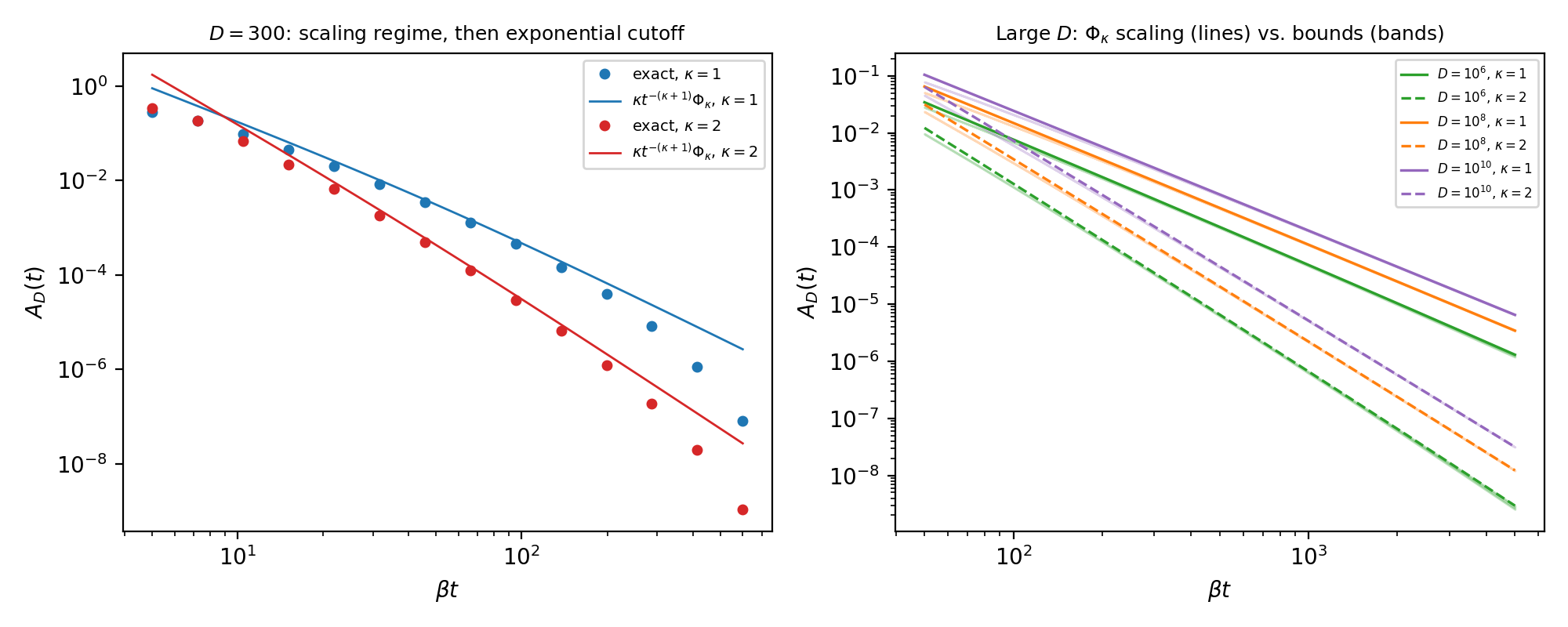}
\caption{Left: exact $A_D(t)$ for $D=300$ compared with the scaling approximation. The exact tail exhibits intermediate algebraic decay followed by an exponential cutoff. Right: scaling approximations for large $D$ with bounds shown as shaded regions. The bounds are visually indistinguishable from the curves for $D\ge10^6$. Time is measured in units of $1/\beta$, with $F(r)=r^\kappa$ on $[0,1]$.}
\label{fig:tail}
\end{figure}

Figure~\ref{fig:tail} compares the exact detection-time tail with the scaling approximation and displays the bounds for larger detection thresholds.

The results identify two requirements for numerical accuracy: sufficiently large $L$ and small $a/t$. At $t=50$, where $a/t\ge0.145$, the scaling approximation exceeds the upper bound by $16$--$40\%$. When $a/t\le0.02$ and $D\ge10^8$, it lies within $2.1\%$ of both bounds. For $D=10^6$ at $t=1000$, the corresponding deviations are at most $1.1\%$ from the upper bound and $7.3\%$ from the lower bound. At $D=10^4$ and $t=1000$, the lower bound is less informative, with a lower to upper ratio of $0.32$. The correction involving $\gamma_E$ improves the leading approximation but does not consistently outperform the full scaling function. These patterns hold for both $\kappa=1$ and $\kappa=2$.

\subsection{Numerical Crossover Beyond the Intermediate Regime}

Theorem~\ref{thm:main} applies when $L=D/(\beta t)\to\infty$. To examine the transition at $t\asymp D/\beta$, set
\[
t=\frac{Ds}{\beta},
\qquad
r=\frac{\beta u}{D}.
\]
Under this scaling, the rescaled population process converges formally to a Feller diffusion with generator
\[
\mathcal{L}f(y)=uyf'(y)+yf''(y),
\qquad 0<y<1.
\]
This motivates the limiting relation
\begin{equation}\label{eq:cross}
\frac{D^{\kappa+1}}{c\kappa\beta^\kappa}
A_D\left(\frac{Ds}{\beta}\right)
\longrightarrow\Psi_\kappa(s),
\end{equation}
where $\Psi_\kappa$ is associated with the first-passage law of the limiting diffusion, integrated against $u^{\kappa-1}du$.

Table~\ref{tab:cross} reports the scaled tail for $\kappa=1$, computed using \eqref{eq:exactG}. For $s\ge0.4$, successive differences decrease by approximately one half when $D$ doubles, indicating convergence toward a common curve. At smaller $s$, convergence is slower, consistent with the greater influence of large rescaled growth rates $u$. The values for $s\ge0.4$ also suggest approximately exponential decay in $s$.

\begin{table}[ht]
\centering\small
\caption{Scaled detection-time tail in \eqref{eq:cross} for $\kappa=1$, $c=\beta=1$, and $F(r)=r$ on $[0,1]$.}
\label{tab:cross}
\begin{tabular}{rrrr}
\toprule
$s$&$D=100$&$D=200$&$D=400$\\
\midrule
0.05&2203&3546&4406\\
0.1&637.4&788.3&893\\
0.2&126&142.8&153\\
0.4&18.25&19.68&20.47\\
0.8&1.529&1.612&1.656\\
1.5&0.05697&0.05979&0.06126\\
\bottomrule
\end{tabular}
\end{table}

Equation~\eqref{eq:cross} is a conjecture supported by the numerical results. In this regime, the martingale bound used in Theorem~\ref{thm:main} has
\[
\eta\approx\frac{2}{u\varepsilon^2},
\]
so it does not yield the same uniform approximation. Establishing the crossover limit requires convergence of the rescaled process and its detection times, together with control of the mixture over $u$. The scale $D/\beta$, approximately $10^7$--$10^{10}$ days for the scenarios considered in Section~\ref{sec:clin}, lies far beyond clinical follow-up.

\section{Mechanism Comparison on Simulated Cohorts}\label{sec:mech}

We examine whether recurrence data distinguish the underlying growth mechanism and whether models that fit early recurrence similarly produce different predictions for later years. We first consider a restricted benchmark, then allow greater flexibility in the growth and dormancy models. We subsequently compare long-term predictions and investigate statistical identifiability.

All models assume
\[
\PP(\tau>t)=\exp\{-UH(t)\},
\]
where $U$ is the mean number of metastatic seeds and $H(t)$ is the probability that a seed reaches the detection threshold $D=10^8$ by time $t$. We set $\beta=0.1$/day and calculate $H(t)$ using $\PP_r(N_t\ge D)$, a lower bound for the exact detection probability.

The martingale bound in Section~\ref{sec:theory} gives an upper approximation that changes the near-critical cumulative incidence by at most $0.04$ percentage points. For the comparisons in Sections~\ref{sec:flex}--\ref{sec:pred}, we also evaluate the detection probabilities using this upper bound. For $\kappa=1$ and all three taper widths, the population AIC contrasts to M2$_f$ and M3 change by at most $0.4\%$, and predicted late recurrence by at most $0.01$ percentage points. The exact detection probabilities lie between the two bounds, but fitted AIC gaps are nonlinear functionals of them, so these are sensitivity analyses at the two bounding probabilities rather than an enclosure of the gaps. Refining the time grid from $0.05$ to $0.0125$ years changes the AIC gaps to flexible dormancy from $5.8$ to $5.9$ and from $63.1$ to $64.0$ in the two representative settings, with negligible changes in late recurrence predictions.

We compare five models:

\begin{itemize}
\item \textbf{M1, near-critical growth:}
$F(r)=(r/r_0)^\kappa$ on $[0,r_0]$, with parameters $(U,\kappa,r_0)$.

\item \textbf{M2, stochastic dormancy:}
a fixed growth rate of $0.012$/day following a lognormal reactivation delay, with parameters $(U,\mu,\sigma)$. This is a simplified benchmark, not a reproduction of the dormancy models of \cite{Sfakianakis2026,CaldwellLander2025}.

\item \textbf{M3, heterogeneous growth:}
lognormal net growth rates, with parameters $(U,m,\sigma)$.

\item \textbf{M1$_w$, tapered near-critical growth:}
\[
f_w(r)\propto
\frac{r^{\kappa-1}}
{1+\exp((r-r_0)/w)},\qquad r>0,
\]
with fixed $w/r_0$ and parameters $(U,\kappa,r_0)$. The case $w=0$ is defined by its limit, M1. For $w>0$, the distribution is regularly varying at zero with index $\kappa$ and satisfies Theorem~\ref{thm:rv}.

\item \textbf{M2$_f$, flexible dormancy:}
M2 with an estimated growth rate $r_g$, giving parameters $(U,\mu,\sigma,r_g)$ and one additional AIC penalty of $2$.
\end{itemize}

\subsection{Initial Benchmark}\label{sec:bench}

\paragraph{Design.}
We generate recurrence from M1 with $r_0=0.01$/day, $\kappa\in\{1,2\}$, and $U$ chosen to give a cumulative incidence of $0.20$ at ten years. M2 and M3 are calibrated to this curve at $25$ equally spaced times between years $4$ and $10$. Their maximum calibration errors are $0.5$ and $1.2$ percentage points, respectively.

We also consider two departures from the fitted model: a growth distribution
\[
F(r)=\frac{r/r_0}{1+\log(r_0/r)}
\]
with $\kappa=1$, and a seeding process spread uniformly over two years. For each setting, we simulate $30$ cohorts with administrative censoring at $15$ or $30$ years and sample sizes of $5000$ or $20000$. The models are fitted by maximum likelihood and compared using AIC. Further details appear in Supplementary Section~S1.

Although calibrated over years $4$--$10$, the models predict different additional recurrence between years $15$ and $30$. For $\kappa=1$, the predictions are $1.37$, $0.34$, and $0.00$ percentage points for M1, M2, and M3, respectively. For $\kappa=2$, they are $0.41$, $0.08$, and $0.00$ percentage points.

\begin{table}[ht]
\centering\small
\caption{Model selection using recurrence after year $10$ in the initial benchmark ($N=20000$, follow-up $30$ years). Models are fitted conditional on no recurrence by year $10$. The final column gives the number of cohorts, out of $20$, selecting M1, M2, and M3.}
\label{tab:late}
\begin{tabular}{lrc}
\toprule
Generating model & Late events & Selected M1/M2/M3\\
\midrule
Near-critical, $\kappa=1$ &767&7/10/3\\
Dormancy, matched to $\kappa=1$ &364&1/12/7\\
Lognormal, matched to $\kappa=1$ &36&1/8/11\\
Near-critical, $\kappa=2$ &329&1/13/6\\
Dormancy, matched to $\kappa=2$ &140&4/10/6\\
Lognormal, matched to $\kappa=2$ &8&0/13/7\\
\bottomrule
\end{tabular}
\end{table}

With full follow-up, AIC selects the generating model in all $30$ cohorts for each of the six correctly specified truths, with median gaps of $60$--$217$ for the near-critical models in the two settings of Supplementary Table~\ref{tab:S1} ($43$--$54$ at $N=5000$ with $15$ years of follow-up). Refitting from ten starting points changes no AIC by more than $0.06$. The population AIC contrast from the Kullback--Leibler divergence also agrees with the observed median ($178$ versus $184$ for $\kappa=1$, $N=20000$, and $15$ years of follow-up).

Most of this separation arises from early recurrence patterns. For the $\kappa=1$ truth against M2, approximately $30\%$ of the population AIC contrast comes from years $0$--$4$ and $60\%$ from years $4$--$10$. The upper limit $r_0$ delays detection under M1, while the fixed growth rate imposes a similar onset under M2. These features explain the strong discrimination in the restricted benchmark.

Using recurrence after year $10$ alone gives a different picture. M1 is selected in only $7$ of $20$ cohorts generated under M1 with $\kappa=1$ (Table~\ref{tab:late}). When M1 is correctly specified, the estimated $\kappa$ has medians of $0.98$--$1.00$ and $1.99$--$2.03$ for the two truths across the three settings. Under alternative mechanisms or misspecified growth and seeding distributions, its interpretation changes. Full results appear in Supplementary Section~S1.

\subsection{Flexible Dormancy and Tapered Growth}\label{sec:flex}

We relax the restrictions of the benchmark by allowing a tapered growth distribution and an estimated dormancy growth rate. The generating model is M1$_w$ with $\kappa\in\{1,2\}$, $w/r_0\in\{0,0.15,0.35\}$, $r_0=0.01$/day, and $U$ calibrated to a ten-year cumulative incidence of $0.20$.

For each truth, we maximize the expected log likelihood through year $15$ and calculate the population AIC contrast, evaluated at the population-optimal parameters,
\[
\Delta\mathrm{AIC}
=2N\,\mathrm{KL}+2(k-3),
\qquad N=20000,
\]
where $k$ is the number of candidate model parameters. Each model is optimized from $22$ starting points, including $20$ random starts. The taper permits earlier detection: for $\kappa=1$, recurrence by year $4$ reaches $3\%$ and $9\%$ when $w/r_0=0.15$ and $0.35$, respectively.

\begin{table}[ht]
\centering\small
\caption{Population AIC contrasts over years $0$--$15$ ($N=20000$). Values in parentheses give the likelihood contributions from years $0$--$4$, $4$--$10$, and $10$--$15$, excluding the parameter penalty. M1 is the model with $w=0$; the correctly specified M1$_w$ has difference zero.}
\label{tab:flex}
\begin{tabular}{rrrrrr}
\toprule
$\kappa$&$w/r_0$&
M2$_f$&
M3&
M2&
M1\\
\midrule
1&0&6 (1/3/1)&1333&178&--\\
1&0.15&63 (24/25/12)&281&$1.8\times10^4$&1924\\
1&0.35&33 (15/8/8)&143&$5.2\times10^5$&3256\\
2&0&7 (1/4/1)&1425&188&--\\
2&0.15&66 (24/26/15)&247&$3.8\times10^4$&2055\\
2&0.35&31 (13/7/9)&128&$1.0\times10^6$&2865\\
\bottomrule
\end{tabular}
\end{table}

Allowing the dormancy growth rate to vary substantially reduces the population AIC contrast. Under the original growth distribution, the gap falls from $178$--$188$ for M2 to $6$--$7$ for M2$_f$. Its estimated growth rate of approximately $3.8$/year is close to $r_0=3.65$/year.

Tapering changes the result. The gap to M2$_f$ rises to $63$--$66$ at $w/r_0=0.15$ and $31$--$33$ at $0.35$. Thus, discrimination depends on the shape of the growth distribution as well as the flexibility of the competing model. M1 fitted with the wrong taper width produces gaps of approximately $1900$--$3300$, largely from early recurrence. The M2$_f$ estimates are stable across starting values, with fitted growth rates of about $3.8$, $9$--$13.5$, and $21$--$26$ per year as the taper increases. For $\kappa=2$ and $w/r_0=0.35$, fitting only years $0$--$10$ places the growth rate at its upper bound of $30$/year, approaching immediate detection after reactivation.

\paragraph{Cohort results.}
We simulate $30$ cohorts per setting for $\kappa=1$, with follow-up to year $15$, and fit M1$_w$, M2$_f$, and M3. The taper width in M1$_w$ is fixed at its generating value.

At $N=20000$, AIC selects M1$_w$ in $28$ of $30$ cohorts for $w/r_0=0$ and all $30$ for $w/r_0=0.15$. The corresponding median AIC gaps to M2$_f$ are $5.1$ and $52$. At $N=5000$, the selection counts are $24$ and $29$ of $30$, with median gaps of $2.5$ and $11.5$. M3 is never selected. These results show that model discrimination depends strongly on the taper and sample size, even when the generating taper width is known.

\subsection{Long-Term Prediction}\label{sec:pred}

We next fit each candidate using the expected likelihood over years $0$--$10$ and compare predicted additional recurrence between years $15$ and $30$, denoted by $\Delta F_{15:30}$.

\begin{table}[ht]
\centering\small
\caption{Additional cumulative incidence between years $15$ and $30$, in percentage points. Candidates are fitted over years $0$--$10$. Parentheses give prediction ratios relative to the truth. The fit columns report the maximum cumulative incidence error over years $4$--$10$, in percentage points, followed by the population AIC contrast at $N=20000$.}
\label{tab:pred}
\begin{tabular}{rrrrrrr}
\toprule
$\kappa$&$w/r_0$&Truth&M2$_f$&
Fit M2$_f$&M3&Fit M3\\
\midrule
1&0&1.37&1.98 (1.45)&0.06; 4&0.00 (0.00)&1.45; 743\\
1&0.15&1.26&0.16 (0.13)&0.24; 25&0.03 (0.02)&0.55; 88\\
1&0.35&0.86&0.21 (0.24)&0.17; 13&0.07 (0.08)&0.42; 57\\
2&0&0.41&0.68 (1.66)&0.07; 5&0.00 (0.00)&1.58; 842\\
2&0.15&0.33&0.03 (0.08)&0.26; 28&0.00 (0.01)&0.54; 85\\
2&0.35&0.17&0.03 (0.17)&0.17; 14&0.01 (0.05)&0.35; 60\\
\bottomrule
\end{tabular}
\end{table}

Flexible dormancy closely reproduces the early cumulative incidence, with maximum differences of $0.06$--$0.26$ percentage points, but predicts between $1.45$ times more and approximately $12$ times less recurrence after year $15$ than the generating model. With a hard cutoff, dormancy predicts greater late risk; with a taper, it predicts less. The lognormal model fits early recurrence less closely and assigns little probability to recurrence after year $15$.

The distinction also appears in cohort fits using observations through year $15$. At $w/r_0=0.15$, the median predicted $\Delta F_{15:30}$ is $1.26$ under M1$_w$ and $0.50$ under M2$_f$ for $N=20000$. For $N=5000$, the corresponding values are $1.21$ and $0.55$, against a generating value of $1.26$. Thus, models with similar early incidence can produce materially different estimates of long-term recurrence.

\subsection{Statistical Identifiability}\label{sec:limits}

We investigate identification within the hard cutoff family $F(r)=(r/r_0)^\kappa$. The results below concern this family and the initial benchmark.

\paragraph{A likelihood ridge.}
Let
\[
Q_r(t)=\PP_r(T_D\le t),
\qquad
H(t)=\int Q_r(t)\,dF(r).
\]
Late recurrence depends weakly on certain changes in seeding intensity and growth rate scale.

\begin{proposition}\label{prop:ridge}
Consider Poisson seeding at time zero with mean $U$ and
\[
F(r)=\left(\frac r{r_0}\right)^\kappa,
\qquad 0\le r\le r_0.
\]
Let $\theta=U/r_0^\kappa$, and consider $n$ independent patients without recurrence by time $T_0$. For two parameter vectors $(U,\kappa,r_0)$ and $(U',\kappa,r_0')$ satisfying
\[
\frac{U}{r_0^\kappa}
=\frac{U'}{(r_0')^\kappa}
=\theta,
\]
choose $r_c\le\min(r_0,r_0')$ and define
\[
B_D=\theta\kappa\int_{r_c}^{\infty}
\bigl[p_D(r)-Q_r(T_0)\bigr]
r^{\kappa-1}\,dr.
\]
The total variation distance between the laws of detection events after $T_0$ satisfies
\[
d_{\mathrm{TV}}\le1-e^{-B_D}\le B_D
\]
for one patient, and
\[
d_{\mathrm{TV}}\le1-e^{-nB_D}
\]
for $n$ independent patients. These bounds also apply to administratively censored observations. Replacing $Q_r(T_0)$ with $\PP_r(N_{T_0}\ge D)$ gives a conservative bound.
\end{proposition}

\emph{Proof.}
The detected seeds form a Poisson process with intensity
\[
U\int \PP_r(T_D\in dt)\,dF(r).
\]
Conditional on no detection before $T_0$, detections after $T_0$ remain Poisson with intensity
\[
\nu_{r_0}(dt)
=\theta\kappa\int_0^{r_0}
r^{\kappa-1}\PP_r(T_D\in dt)\,dr.
\]
Two models with the same $\theta$ have identical intensity contributions below $\min(r_0,r_0')$. If $r_0<r_0'$, the remaining contribution has total mass at most
\[
\theta\kappa\int_{r_0}^{\infty}
[p_D(r)-Q_r(T_0)]r^{\kappa-1}\,dr
\le B_D.
\]
Poisson processes whose intensities differ by a nonnegative measure of mass $m$ can be coupled to agree with probability at least $e^{-m}$. This yields the stated bounds for one patient and, by independence, for $n$ patients. $\square$

\emph{Monotonicity of the numerical proxy.}
The approximation $\PP_r(N_t\ge D)$ is increasing in $t$ when $t\le(D-1)/\beta$, because
\[
\frac{\partial}{\partial t}
\log\PP_r(N_t\ge D)
=
\frac{
re^{-rt}\left[(D-1)r-\beta(1-e^{-rt})\right]
}{
(1-e^{-rt})(\beta+r-\beta e^{-rt})
}
\]
and $1-e^{-rt}\le rt$. This interval covers the simulated follow-up periods. Proposition~\ref{prop:ridge} uses the exact detection law. The bound concerns patients who are event-free at $T_0$; the number of earlier recurrences carries additional information about $(U,r_0)$, because the eventual detection probability is approximately proportional to $r_0$ when $r_0\ll\beta$. It also concerns one direction in parameter space, along which $\theta$ is fixed, and is a bound rather than exact non-identifiability.

For $\kappa=1$, $T_0=10$ years, and $\theta=1.62$ years, computed with the population-size expression (which makes the bound conservative), the values of $B_D$ are
\[
4.7\times10^{-4},\quad
1.7\times10^{-5},\quad
5.9\times10^{-7},\quad
1.9\times10^{-8}
\]
at $r_c=0.005,0.006,0.007,0.008$/day, respectively. With $16000$ patients free of recurrence at year $10$, the corresponding total variation bounds are $0.9995$, $0.24$, $0.0093$, and $3\times10^{-4}$.

For equal $\theta$, the late cumulative hazard
\[
U\{H(t)-H(10)\}
\]
takes values $0.0173$, $0.0312$, $0.0417$, $0.0490$, and $0.0514$ at years $12$, $15$, $20$, $30$, and $40$ for $\theta=1.62$ years, agreeing to four digits for $r_0$ between $0.007$ and $0.2$/day. In particular, when $\min(r_0,r_0')\ge0.007$/day, the total variation bound is below $0.01$. Any test between these parameter vectors therefore has a sum of error probabilities of at least $0.99$. The bound establishes a pronounced likelihood ridge in $(U,r_0)$ along $\theta=U/r_0^\kappa$ for recurrence observed after year $10$.

\paragraph{Profile likelihood for $\kappa$.}
The ridge in $(U,r_0)$ does not prevent inference for $\kappa$ within the specified family. For one cohort with $N=20000$, $30$ years of follow-up, $765$ late events, and true $\kappa=1$, the profile likelihood estimate is $\hat\kappa=0.92$. The profile deviances at $\kappa=0.25,0.5,0.75,1,1.5,2,3,4$ are
\[
29.7,\ 10.9,\ 1.5,\ 0.3,\ 14.4,\ 46.3,\ 151.7,\ 296.8.
\]
The $95\%$ interval based on the $3.84$ cutoff excludes both small and large values of $\kappa$.

For these same late events, the best M2 fit has a log likelihood $0.31$ units above M1, while M2$_f$ improves it by $1.98$ units with one additional parameter. The best M3 fit is $0.26$ units below M1. Thus, $\kappa$ can be estimated within the near-critical family even when other mechanisms achieve comparable likelihoods.

\paragraph{Coverage of the profile interval.}
We evaluate the $95\%$ profile likelihood interval for $\kappa$ in $900$ simulated cohorts, comprising $150$ cohorts for each of three generating distributions and two sample size and follow-up settings. Each cohort is analyzed using the full likelihood and the likelihood conditional on no recurrence by year $10$.

The intensity $U$ is profiled analytically, while $r_0$ is optimized using a grid followed by bounded refinement. Mixture integrals are evaluated on a logarithmic growth rate grid with spacing $0.005$, using exact cell probabilities under $F$. The relative quadrature errors for late increments and hazards are approximately $10^{-6}$, with numerical differentiation adding an error of order $10^{-4}$.

For correctly specified models, coverage ranges from $92$--$95\%$ under the full likelihood and $93$--$97\%$ under the late likelihood, with Monte Carlo standard errors near two percentage points. At $N=20000$ and $30$ years of follow-up, the late likelihood ratio statistic has means of $0.99$ and $0.90$ and empirical $95$th percentiles of $4.09$ and $3.93$ for $\kappa=1$ and $2$, respectively, consistent with the $\chi_1^2$ reference distribution.

At $N=5000$ and $15$ years of follow-up, the late likelihood interval remains open in $70$--$78\%$ of cohorts. Under the growth distribution with a slowly varying factor, fitting the exact power law produces $\hat\kappa\approx1.9$--$2.0$, with zero coverage of the underlying index under the full likelihood. These results distinguish uncertainty within a specified family from the effects of model misspecification.

\begin{table}[ht]
\centering\small
\caption{Coverage of the $95\%$ profile likelihood interval for $\kappa$, with $150$ cohorts per generating distribution and setting. Full and late analyses use the same cohorts. Open intervals are counted as covering when they contain the true value.}
\label{tab:cover}
\begin{tabular}{lrrlrrrr}
\toprule
Truth&$N$&FU&Likelihood&
Coverage \%&Median $\hat\kappa$&
Median width&Open \%\\
\midrule
$\kappa=1$&20000&30&full&94.0&1.00&0.15&0\\
$\kappa=1$&20000&30&late&93.3&1.02&0.54&0\\
$\kappa=1$&5000&15&full&93.3&1.01&0.43&0\\
$\kappa=1$&5000&15&late&96.7&1.16&--&78\\
$\kappa=2$&20000&30&full&94.7&2.01&0.22&0\\
$\kappa=2$&20000&30&late&94.7&2.08&1.00&0\\
$\kappa=2$&5000&15&full&92.0&2.00&0.53&0\\
$\kappa=2$&5000&15&late&93.3&2.49&--&70\\
$\kappa=1$, log factor&20000&30&full&0.0&1.88&0.21&0\\
$\kappa=1$, log factor&20000&30&late&10.0&1.60&0.82&0\\
$\kappa=1$, log factor&5000&15&full&0.0&1.96&0.52&0\\
$\kappa=1$, log factor&5000&15&late&88.0&2.18&--&68\\
\bottomrule
\end{tabular}
\end{table}

\paragraph{Competing mortality.}
We examine independent mortality with constant hazard $\mu=0.02$, $0.05$ or $0.10$ per year, in $30$ cohorts of $20000$ patients per generating model, followed for $15$ years. We compare an analysis that censors patients at death with one that treats deceased patients as free of recurrence through the end of follow-up.

Under independence, the observed cumulative incidence is
\[
F_R^{\mathrm{obs}}(t)
=\int_0^t e^{-\mu s}\,dF_R(s).
\]
At $\mu=0.05$, the ten-year incidence for the $\kappa=1$ truth decreases from $20.0\%$ to $14.8\%$, while the mean number of observed recurrences falls from approximately $4490$ to $3220$.

With death treated as independent censoring, the median estimates remain $1.00$--$1.01$ for $\kappa=1$ and $2.01$--$2.03$ for $\kappa=2$. All model selections remain unchanged, although the median AIC gap decreases from $184$ to $103$ as mortality increases to $\mu=0.10$.

Treating deaths as patients without recurrence instead produces substantial upward bias. The median estimates become $1.18$, $1.45$, and $1.87$ for $\kappa=1$, and $2.19$, $2.46$, and $2.86$ for $\kappa=2$, as $\mu$ increases. Thus, in these simulations, treating independent death as censoring produced no appreciable bias in $\hat\kappa$ within the generating family, whereas ignoring death distorted the inferred growth distribution.

The simulations establish three findings. First, discrimination between recurrence mechanisms depends on the growth distribution, model flexibility, and cohort size. Second, models that reproduce early recurrence closely can imply substantially different risks in later years. Third, late recurrence provides limited information about some growth parameters, as quantified by the total variation bound and the profile likelihood results. The conclusions are established under the stated growth, seeding, and observation models; the tapered cohort comparisons use the generating taper width.

\section{Clinical Interpretation and Identifiability of \texorpdfstring{$\kappa$}{kappa}}\label{sec:clin}

\subsection{Clinical Parameter Scenarios}

Published studies provide plausible parameter scales for illustrating the model (Table~\ref{tab:scen}). The growth and death rates come from limited experimental or patient-specific observations and are used as reference values rather than calibrated population parameters.

\begin{table}[ht]
\centering\small
\caption{Reported magnitudes motivating the parameter scenarios.}
\label{tab:scen}
\begin{tabular}{p{3.2cm}p{6.5cm}p{4.5cm}}
\toprule
Quantity & Reported value & Use here\\
\midrule
Detection size $D$ &
$4.19\times10^6$ cells for a lesion of diameter $0.2$ cm at $10^9$ cells/cm$^3$ \cite{AvanziniAntal2019}; at the same density, $10^8$ and $10^9$ cells correspond to diameters of approximately $0.58$ and $1.24$ cm &
$D=4.19\times10^6,10^8,10^9$\\

Net growth $r$ &
Colorectal metastasis growth approximately $0.0041$/day ($1.48$/year; s.d.\ $0.34$/year) from ten lung metastases in one patient \cite{Hochman2019}; doubling time $93$ days, corresponding to $0.0075$/day, from three lung metastases in one patient \cite{Hochman2020} &
Reference scales for $r_0$\\

Death rate $\beta$ &
Approximately $0.18$/day, inferred from a birth rate of $0.25$/day and net growth of $0.069$/day for panitumumab-resistant cells \cite{Diaz2012} &
$\beta=0.1$/day for illustration\\
\bottomrule
\end{tabular}
\end{table}

The growth rates dominating Theorem~\ref{thm:main} at time $t$ are near $r_*=a/t$. Table~\ref{tab:rstar} reports these rates for $\beta=0.1$/day.

\begin{table}[ht]
\centering\small
\caption{Scaling quantities and dominant growth rates $r_*=a/t$ for $\beta=0.1$/day.}
\label{tab:rstar}
\begin{tabular}{rrrrr}
\toprule
$D$ & Horizon & $L$ & $a$ & $r_*$ (day$^{-1}$)\\
\midrule
$4.19\times10^6$&5 y&$2.29\times10^4$&12.57&0.0069\\
&10 y&$1.15\times10^4$&11.82&0.0032\\
&20 y&$5.74\times10^3$&11.06&0.0015\\
$10^8$&5 y&$5.48\times10^5$&15.98&0.0088\\
&10 y&$2.74\times10^5$&15.24&0.0042\\
&20 y&$1.37\times10^5$&14.50&0.0020\\
$10^9$&5 y&$5.48\times10^6$&18.43&0.0101\\
&10 y&$2.74\times10^6$&17.70&0.0048\\
&20 y&$1.37\times10^6$&16.96&0.0023\\
\bottomrule
\end{tabular}
\end{table}

The numerical analysis suggests a crossover at $t\asymp D/\beta$, well beyond clinical follow-up. Within clinically relevant horizons, the scaling approximation requires the growth distribution to follow $F(r)=cr^\kappa$ near the dominant rates $r_*=a/t$, with $r_0$ sufficiently larger than $r_*$. For the illustrative values $r_0=0.0041$--$0.02$/day, the approximate onset $\log D/r_0$ ranges from $2$ to $14$ years across the detection thresholds. The scenarios give $r_*/\beta=0.015$--$0.10$, within the range examined numerically in Section~\ref{sec:num}.

Corollary~\ref{cor:ratio} predicts that doubling follow-up reduces the excess relapse probability by a limiting factor of $2^{-(\kappa+1)}$. Table~\ref{tab:ratio} gives the finite-$L$ ratios, which are slightly smaller than this limit.

\begin{table}[ht]
\centering\small
\caption{Predicted ratios $A_D(2t)/A_D(t)$ from the scaling approximation, with $\beta=0.1$/day. The limiting ratios are $0.250$ for $\kappa=1$ and $0.125$ for $\kappa=2$.}
\label{tab:ratio}
\begin{tabular}{llrr}
\toprule
$D$ & Interval & $\kappa=1$ & $\kappa=2$\\
\midrule
$4.19\times10^6$&5 y $\to$ 10 y&0.223&0.105\\
$4.19\times10^6$&10 y $\to$ 20 y&0.221&0.104\\
$10^8$&5 y $\to$ 10 y&0.228&0.109\\
$10^8$&10 y $\to$ 20 y&0.227&0.109\\
$10^9$&5 y $\to$ 10 y&0.231&0.111\\
$10^9$&10 y $\to$ 20 y&0.230&0.111\\
\bottomrule
\end{tabular}
\end{table}

The scaling law also predicts declining relapse rates. Let
\[
S(t)=\PP(\tau_D>t),
\qquad
E(t)=S(t)-q_D.
\]
The average annual relapse rate over $[t_1,t_2]$, among patients event-free at $t_1$, is
\[
\bar\lambda_{t_1:t_2}
=
\frac{E(t_1)-E(t_2)}
{(t_2-t_1)S(t_1)}.
\]
If $E(2t)/E(t)\approx\rho$ over successive doubling intervals (Corollary~\ref{cor:ratio} guarantees this only asymptotically; at fixed clinical horizons it is an approximation whose accuracy depends on how far the intermediate regime has developed), then
\[
\frac{\bar\lambda_{10:20}}{\bar\lambda_{5:10}}
\approx
\frac{\rho}{2}\frac{S(5)}{S(10)}.
\]
At the clinical $L$ of Table~\ref{tab:ratio}, $\rho/2\approx0.11$ ($\kappa=1$) and $0.05$ ($\kappa=2$), and $\rho/2<1/4$ for every $\kappa>0$ in the limit. For the simulated truths of Section~\ref{sec:mech}, which include the factor $S(5)/S(10)$, the ratio is $0.12$--$0.15$ when $\kappa=1$ and $0.06$--$0.07$ when $\kappa=2$.

This decline contrasts with the approximately steady distant recurrence rates reported among $62{,}923$ women with oestrogen-receptor-positive breast cancer after completing five years of endocrine therapy \cite{Pan2017}. For node-negative disease, annual distant recurrence rates were approximately $1.0\%$ during years $5$--$10$ and $1.1\%$ during years $10$--$20$; corresponding rates for women with one to three positive nodes were $1.9\%$ and $1.7\%$. These rate ratios, about $0.9$--$1.1$, are far above the model's prediction, since $S(5)/S(10)$ is at most about $1.25$ in that population.

Thus, within the intermediate scaling regime, near-critical growth heterogeneity alone does not reproduce the relatively steady late recurrence observed in these cohorts. Additional mechanisms, including delayed reactivation, variation in seeding times, or treatment effects, may influence the clinical pattern.

\subsection{Identification from Observed Recurrence}

Detected metastases are selected according to their probability of reaching the detection threshold. If $F$ has density $f$, their growth-rate distribution is
\[
f_{R\mid T_D<\infty}(r)
=
\frac{p_D(r)f(r)}
{\int p_D(u)f(u)\,du},
\qquad
p_D(r)\longrightarrow\frac{r}{\beta+r}
\quad(D\to\infty).
\]

For fixed $D$, $p_D(r)\to1/D$ as $r\downarrow0$, whereas in the intermediate range
\[
\frac{\beta}{D}\ll r\ll\beta,
\qquad
p_D(r)\approx\frac r\beta.
\]
Consequently, when $f(r)\propto r^{\kappa-1}$ near zero, the density among detected lineages in this range is proportional to $r^\kappa$. This additional factor of $r$ explains the exponent $\kappa+1$ in Theorem~\ref{thm:main}.

Inference for $\kappa$ must therefore account for detection selection and the assumed growth mechanism. As the simulations in Section~\ref{sec:mech} demonstrate, recurrence timing can identify $\kappa$ within a specified model, while competing mechanisms and model misspecification can substantially alter its interpretation.

\section{Discussion}\label{sec:discussion}

We established an intermediate-time scaling law for detection under heterogeneous near-critical growth, with an explicit scaling function and an Euler--Mascheroni correction. The leading law extends to regularly varying growth-rate distributions and yields a follow-up ratio determined by $\kappa$. Numerical calculations map where the approximation is accurate, which requires both large $L$ and small $a/t$, and provide evidence for a crossover limit.

The simulations show that distinguishing recurrence mechanisms depends on model flexibility and the growth-rate distribution. Allowing flexible dormancy substantially reduces likelihood separation, while models fitting early recurrence closely can predict late risks differing by factors of up to $12$. A total variation bound identifies a likelihood ridge in seeding intensity and growth rate scale, while the coverage study demonstrates the sensitivity of inference for $\kappa$ to model misspecification.

The theory establishes an exponential upper bound at fixed detection thresholds, while the crossover limit remains conjectural. The clinical parameters are illustrative, and the mechanism comparisons are simulation based. Within the intermediate scaling regime, the predicted decline in relapse rates is steeper than the approximately steady late recurrence reported for oestrogen-receptor-positive breast cancer \cite{Pan2017}. Extensions incorporating treatment effects, delayed reactivation, variable seeding times, and time-varying competing mortality may provide a fuller account of clinical recurrence.

\section*{Data Availability}

The code and numerical data supporting this study are publicly available on Zenodo at
\url{https://doi.org/10.5281/zenodo.24572390}.
The repository contains the simulation scripts, numerical results underlying the tables and figures,
and documentation for reproducing the analyses. No individual patient-level data were used;
clinical values presented for illustration were obtained from the published literature cited in the manuscript.

\bibliographystyle{unsrt}
\bibliography{refs}
\clearpage

\section*{Supplementary Material}
\addcontentsline{toc}{section}{Supplementary Material}
\setcounter{table}{0}
\renewcommand{\thetable}{S\arabic{table}}
\renewcommand{\theHtable}{S\arabic{table}} 

\subsection*{S1\quad Initial Benchmark: Full Results}

We examine the initial benchmark of Section~\ref{sec:bench}, with M1 defined by $F(r)=(r/r_0)^\kappa$ on $[0,r_0]$. The competing models are M2, with a fixed growth rate of $0.012$/day following dormancy, and M3, with lognormal growth rates. Both alternatives are calibrated by least squares to M1 cumulative incidence at $25$ time points between years $4$ and $10$.

\paragraph{Numerical method.}
Mixture integrals for M1 and M3 are computed on a logarithmic growth rate grid using exact $F$-mass weights, as described in Section~\ref{sec:limits}. The regularly varying truth uses $256$-node Gauss--Legendre quadrature in $v=F(r)$, with relative late hazard error below $10^{-5}$ at the generating parameters. The final integration methods resolve the late hazard and recurrence increments required for likelihood estimation. Tables~\ref{tab:S1} and~\ref{tab:S2} report the results.

\begin{table}[ht]
\centering\small
\caption{Full follow-up simulation results from $30$ cohorts per setting. Selection is based on minimum AIC; $\Delta$AIC is the median gap to the second-best model. The final column gives the median error in M1 predicted cumulative incidence at year $30$, in percentage points.}
\label{tab:S1}
\begin{tabular}{lcrrrr}
\toprule
Generating model & Selected & $\Delta$AIC & Median $\hat\kappa$ & IQR & CI$_{30}$ error\\
\midrule
\multicolumn{6}{l}{\emph{$N=20000$, follow-up $15$ years}}\\
Near-critical, $\kappa=1$&M1 (30/30)&184&1.00&[0.96, 1.04]&+0.01\\
Dormancy (matched to $\kappa=1$)&M2 (30/30)&196&1.21&[1.16, 1.23]&+0.63\\
Lognormal (matched to $\kappa=1$)&M3 (30/30)&1713&0.63&[0.54, 0.71]&+1.15\\
Near-critical, $\kappa=2$&M1 (30/30)&187&2.03&[1.98, 2.07]&+0.02\\
Dormancy (matched to $\kappa=2$)&M2 (30/30)&202&2.16&[2.10, 2.20]&+0.22\\
Lognormal (matched to $\kappa=2$)&M3 (30/30)&1240&1.48&[1.41, 1.55]&+0.37\\
Near-critical, $F$ with log factor&M1 (30/30)&217&1.98&[1.92, 2.02]&-0.09\\
Near-critical, seeding over $2$ years&M2 (30/30)&313&0.53&[0.48, 0.56]&+1.17\\
\multicolumn{6}{l}{\emph{$N=5000$, follow-up $30$ years}}\\
Near-critical, $\kappa=1$&M1 (30/30)&60&0.99&[0.93, 1.04]&-0.06\\
Dormancy (matched to $\kappa=1$)&M2 (30/30)&70&1.48&[1.44, 1.53]&-0.18\\
Lognormal (matched to $\kappa=1$)&M3 (30/30)&430&1.19&[1.06, 1.32]&-0.39\\
Near-critical, $\kappa=2$&M1 (30/30)&61&1.99&[1.94, 2.06]&-0.05\\
Dormancy (matched to $\kappa=2$)&M2 (30/30)&64&2.35&[2.31, 2.42]&-0.14\\
Lognormal (matched to $\kappa=2$)&M3 (30/30)&310&1.86&[1.74, 2.00]&-0.37\\
Near-critical, $F$ with log factor&M1 (30/30)&72&1.89&[1.81, 1.93]&-0.05\\
Near-critical, seeding over $2$ years&M2 (30/30)&60&0.81&[0.75, 0.87]&-0.25\\
\bottomrule
\end{tabular}
\end{table}

\begin{table}[ht]
\centering\small
\caption{Model selection using events after year $10$, conditional on no earlier recurrence. Late events are mean counts; selection frequencies are reported for M1, M2, and M3 over $20$ cohorts.}
\label{tab:S2}
\begin{tabular}{lrcr}
\toprule
Generating model & Late events & Selected M1/M2/M3 & Cohorts\\
\midrule
\multicolumn{4}{l}{\emph{$N=20000$, follow-up $30$ years}}\\
Near-critical, $\kappa=1$&767&7/10/3&20\\
Dormancy (matched to $\kappa=1$)&364&1/12/7&20\\
Lognormal (matched to $\kappa=1$)&36&1/8/11&20\\
Near-critical, $\kappa=2$&329&1/13/6&20\\
Dormancy (matched to $\kappa=2$)&140&4/10/6&20\\
Lognormal (matched to $\kappa=2$)&8&0/13/7&20\\
\multicolumn{4}{l}{\emph{$N=20000$, follow-up $15$ years}}\\
Near-critical, $\kappa=1$&494&0/12/8&20\\
Dormancy (matched to $\kappa=1$)&295&3/11/6&20\\
Lognormal (matched to $\kappa=1$)&36&3/8/9&20\\
Near-critical, $\kappa=2$&248&0/14/6&20\\
Dormancy (matched to $\kappa=2$)&125&2/11/7&20\\
Lognormal (matched to $\kappa=2$)&8&1/9/10&20\\
\multicolumn{4}{l}{\emph{$N=5000$, follow-up $30$ years}}\\
Near-critical, $\kappa=1$&191&4/13/3&20\\
Dormancy (matched to $\kappa=1$)&90&6/7/7&20\\
Lognormal (matched to $\kappa=1$)&8&0/7/13&20\\
Near-critical, $\kappa=2$&81&2/15/3&20\\
Dormancy (matched to $\kappa=2$)&33&1/10/9&20\\
Lognormal (matched to $\kappa=2$)&2&4/12/4&20\\
\bottomrule
\end{tabular}
\end{table}

\paragraph{Simulation findings.}
With full follow-up, AIC selects the generating model in all $30$ cohorts for each correctly specified mechanism (Table~\ref{tab:S1}). The observed median AIC gaps agree with their population Kullback--Leibler counterparts; for example, the population and observed gaps are $178$ and $184$ for the $\kappa=1$ near-critical truth at $N=20000$ and $15$ years of follow-up. Multistart optimization changes no AIC by more than $0.06$.

Most of the benchmark separation arises before year $10$. For the $\kappa=1$ truth against M2, approximately $30\%$ of the population AIC contrast comes from years $0$--$4$, $60\%$ from years $4$--$10$, and $10\%$ from years $10$--$15$. The early differences reflect the hard growth cutoff and the fixed growth rate in M2. When fitting only events after year $10$, discrimination declines sharply: for the $\kappa=1$ near-critical truth at $N=20000$, M1 is selected in $7$ of $20$ cohorts with $30$ years of follow-up and none with $15$ years (Table~\ref{tab:S2}).

When M1 is correctly specified, estimates of $\kappa$ are close to their generating values. With a slowly varying factor, the fitted power law instead gives $\hat\kappa=1.89$--$1.98$ for a true regular variation index of $1$. Other generating mechanisms also change its interpretation. A two-year seeding window, for example, leads AIC to select dormancy in every cohort. With $15$ years of follow-up and the $\kappa=1$ truths, fitting M1 to dormancy, lognormal growth, or spread-out seeding overpredicts recurrence at year $30$ by approximately $0.6$--$1.2$ percentage points (Table~\ref{tab:S1}). These results illustrate the sensitivity of mechanism identification and long-term prediction to model specification.

\end{document}